\documentclass[aps,prb,reprint,superscriptaddress,nofootinbib,longbibliography]{revtex4-2}

\usepackage{amsmath,amssymb,amsfonts}
\usepackage{bm}
\usepackage{graphicx}
\usepackage{algpseudocode}
\usepackage{xcolor}
\usepackage[colorlinks=true,linkcolor=blue!50!black,citecolor=blue!50!black,urlcolor=blue!50!black]{hyperref}
\usepackage{CJKutf8}

\newcounter{alg}

\newcommand{\ket}[1]{|#1\rangle}
\newcommand{\bra}[1]{\langle#1|}
\newcommand{\braket}[2]{\langle#1|#2\rangle}
\newcommand{\veps}{\varepsilon}
\newcommand{\diag}{\mathrm{diag}}
\newcommand{\rank}{\mathrm{rank}}
\newcommand{\Nb}{N_{\mathrm b}}
\newcommand{\Efb}{E_{\mathrm{fb}}}
\newcommand{\Dmb}{D_{\mathrm{mb}}}
\newcommand{\Zmb}{Z_{\mathrm{mb}}}

\begin{document}
\begin{CJK*}{UTF8}{bsmi}

\title{Localized states in degenerate single- and many-body subspaces via
  constrained \texorpdfstring{$\ell_1$}{l1} minimization}

\author{Matheus de Sousa}
\affiliation{School of Physics and Astronomy, Shanghai Jiao Tong University, Shanghai 200240, China}

\author{Wei Ku (\CJKfamily{bsmi}顧威)}
\thanks{Contact author: weiku@sjtu.edu.cn}
\affiliation{School of Physics and Astronomy, Shanghai Jiao Tong University, Shanghai 200240, China}

\begin{abstract}
Macroscopically degenerate subspaces, most prominently flat bands, host
maximally localized eigenstates, the \emph{compact localized states} (CLS),
that diagonalization does not return directly.  We formulate their extraction as
a constrained $\ell_1$ minimization over the degenerate subspace and solve it by
iteratively reweighted least squares (IRLS), in which each step is a small
Hermitian eigenproblem.  For interacting particles, where the Fock-space
amplitude is not a density, we instead minimize a smoothed $\ell_1$ norm of the
one-body site density $\rho_i=\bra{\Psi}\hat n_i\ket{\Psi}$ over a degenerate
many-body manifold, and the iteration reduces \emph{exactly} to the
single-particle algorithm at one particle.  In the sawtooth flat band
single-particle IRLS recovers a complete basis of three-site CLS, and in the
nearly flat lowest Hofstadter subband, which has no compact states, it returns
Gaussian coherent states that span the subband.  For the interacting sawtooth
Bose--Hubbard model, solved by exact diagonalization, density-IRLS recovers the
configuration classes of two and three bosons, ordered by how strongly the
occupied CLS overlap.  Only configurations of non-overlapping CLS are exactly
degenerate, and the others form interaction bands that separate cleanly once
the ring is large enough.  For fermions at filling $1/3$ of the Hofstadter
subband, a lattice Laughlin state, density-IRLS returns a uniform density on the
topologically degenerate ground manifold and a single localized quasihole on the
quasihole manifold.
\end{abstract}

\maketitle
\end{CJK*}

\section{Introduction}
\label{sec:intro}

Flat bands provide a natural route to strong interaction effects, geometric
frustration, and unconventional localization in condensed matter and synthetic
quantum systems~\cite{Leykam2018,Rhim2021}.  Their single-particle eigenstates
are often organized around \emph{compact localized states} (CLS), namely
eigenstates whose amplitudes vanish outside a finite set of lattice
sites~\cite{Mukherjee2015}.  The existence and completeness of CLS underlie
standard flat-band constructions~\cite{Mielke1991,Tasaki1992} and are closely tied
to phenomena such as Aharonov--Bohm caging~\cite{Vidal1998,Mukherjee2018}.  The same question arises beyond exact
flat bands: Landau levels are macroscopically degenerate, and their most localized
states are Gaussian coherent states~\cite{Perelomov1971,Bargmann1971}, whose
lattice analog lives in the magnetic subbands of the Hofstadter
model~\cite{Hofstadter1976}.

In analytically designed models one can often write CLS directly by inspection,
using local destructive-interference conditions~\cite{Flach2014,Maimaiti2017}, and
coherent states follow in
closed form from the Landau-level projector.  The situation is less
transparent when the Hamiltonian is generated numerically, when the unit cell is
large, or when one works with quasicrystalline~\cite{Oktel2021} or magnetic
tight-binding problems.  In such settings one typically has access only to a degenerate
eigenspace at energy $E_0$, represented either as a null space of
$H-E_0\mathbf{I}$ or as a collection of band eigenvectors.  The practical
question is then how to extract from that subspace the most localized states and
how to determine whether they span the full manifold.

The central observation is that this search can be
cast as a sparse optimization problem in any degenerate subspace.  The ideal
objective is support minimization in the site basis, which is combinatorial.  We
therefore replace it by a constrained $\ell_1$ minimization over the subspace
coefficients and solve the resulting problem by iteratively reweighted least
squares (IRLS), a standard sparsity-promoting strategy adapted here to the
geometry of a normalized degenerate subspace.  Related constructions minimize a
quadratic spread over orthonormal orbitals (maximally localized Wannier
functions~\cite{Marzari1997,Marzari2012}), build localized non-orthogonal bases of
an eigensubspace variationally~\cite{E2010} or from selected columns of its
projector~\cite{Damle2015}, or add an $\ell_1$ penalty to an energy functional to
obtain compactly supported orthonormal modes~\cite{Ozolins2013}.  Here, by
contrast, the energy is fixed by restricting to the degenerate subspace, no
orthogonality is imposed, and the $\ell_1$ objective favors strictly compact
support.  This gives a computational route
from a numerically obtained degenerate manifold to maximally localized states
without guessing their spatial structure in advance.

The open question addressed in this paper is the \emph{many-body} analog.  When
identical bosons and a local repulsion are added to a flat band, the kinetic
degeneracy is lifted by the interaction energy alone, and one expects a hierarchy
of many-body configurations split by how strongly the occupied CLS
overlap~\cite{Huber2010,Tovmasyan2013,Derzhko2015,Danieli2020,Zhang2024}.  Standard diagonalization
returns arbitrary delocalized superpositions within each near-degenerate
manifold.  The difficulty is that the natural single-particle objective, the
$\ell_1$ norm of the wavefunction amplitude, has no many-body counterpart,
because the Fock-space amplitude is not a density.  Our resolution is to apply an
$\ell_1$ principle to the quantity that is actually localized in the interacting
problem: the physical one-body site density
$\rho_i=\bra{\Psi}\hat n_i\ket{\Psi}$.  Minimizing a smoothed $\ell_1$ of
$\rho_i$ over a degenerate many-body manifold yields a reweighted eigenvalue
iteration that reduces exactly to single-particle $\ell_1$ CLS extraction at one
particle.

The remainder of the paper is organized as follows.
Section~\ref{sec:method} formulates localized-state extraction as a constrained
$\ell_1$ minimization of the one-body density over a degenerate or
quasi-degenerate subspace and derives the IRLS iteration
(Secs.~\ref{sec:problem}--\ref{sec:irls}).  The single-particle CLS
algorithm emerges as the one-particle limit (Sec.~\ref{sec:sp_limit}), and the
enumeration and completeness diagnostics follow (Sec.~\ref{sec:outputs}).
Section~\ref{sec:sp_bench} benchmarks the single-particle limit on three
subspaces.  The analytically solvable equilateral triangle
(Sec.~\ref{sec:ex_triangle}) makes the selection mechanism and the basin
structure explicit.  In the lowest Hofstadter subband (Sec.~\ref{sec:hofstadter}),
a nearly flat band without compact states, IRLS recovers Gaussian coherent
states.  In the sawtooth flat band (Sec.~\ref{sec:sawtooth_sp}) the recovered
three-site $V$-CLS form a complete basis.  Section~\ref{sec:sawtooth_mb} is the main result: the
interacting sawtooth Bose--Hubbard model, the interaction bands of its
flat-band sector on finite rings, and the density-IRLS recovery of the support hierarchy for
two and three bosons.  Section~\ref{sec:fci} applies density-IRLS to a
$\nu=1/3$ fractional Chern insulator in the lowest Hofstadter subband, where the
ground-state degeneracy is topological.  Section~\ref{sec:discussion}
discusses the unification of single- and many-body localized-state extraction and
outlines future directions.  Technical details are collected in the appendix.

\section{Localized states in a degenerate subspace via constrained
  \texorpdfstring{$\ell_1$}{l1} minimization}
\label{sec:method}

In both the single- and the many-body problem, diagonalization fixes a
low-energy subspace (an exactly degenerate flat band, or a narrow quasi-degenerate
cluster of many-body eigenstates) but returns an arbitrary delocalized basis for
it.  We extract its most localized states by minimizing an $\ell_1$ measure of
the one-body density over the subspace.  When the subspace is exactly degenerate,
every state in it is an eigenstate of $H$, and the minimizer is the maximally
localized eigenstate.  When it is only quasi-degenerate (a narrow interaction band
or a nearly flat magnetic subband), the minimizer is generically not an
eigenstate but a representative of the band with maximally localized density,
and its few-percent density leakage (Sec.~\ref{sec:recovery}) is the fingerprint
of the quasi-degeneracy.

\subsection{The localization problem}
\label{sec:problem}

Let $\mathcal{V}$ be the relevant $d$-dimensional subspace and let $Z$ be an
orthonormal basis whose columns span it.  In the single-particle problem
$\mathcal{V}=\ker(H-E_0\mathbf{I})$ is the degenerate eigenspace of a flat band
at energy $E_0$, and $Z$ is obtained from the singular value decomposition of
$H-E_0\mathbf{I}$ or by collecting the flat-band eigenvectors.  In the many-body
problem $\mathcal{V}$ is a (quasi-)degenerate manifold of Fock-space eigenvectors
and $Z$ collects them.  Any normalized state in the subspace is
\begin{equation}
  \ket{\Psi}=Z\,\mathbf{c},
  \qquad
  \mathbf{c}\in\mathbb{C}^d,
  \qquad
  \|\mathbf{c}\|_2=1 .
  \label{eq:psi_Zc}
\end{equation}

The quantity that is localized, and that has the same meaning in both
regimes, is the one-body site density.  For $\ket{\Psi}=Z\mathbf{c}$,
\begin{equation}
  \rho_i(\mathbf{c}) = \bra{\Psi}\hat n_i\ket{\Psi}
  = \mathbf{c}^{\dagger} M_i\,\mathbf{c},
  \qquad
  M_i = Z^{\dagger}\,\hat n_i\,Z ,
  \label{eq:Mdef}
\end{equation}
where $\hat n_i$ is the number operator on site $i$ and each
$M_i\in\mathbb{C}^{d\times d}$ is Hermitian and positive semidefinite (PSD).  A
maximally localized state is one whose density occupies as few sites as possible,
i.e.\ a minimizer of the support
\begin{equation}
  \min_{\|\mathbf{c}\|_2=1}\bigl\|\bm{\rho}(\mathbf{c})\bigr\|_0 ,
  \label{eq:l0_problem}
\end{equation}
where $\|\cdot\|_0$ counts the occupied sites.  Equation~\eqref{eq:l0_problem}
is combinatorial, so we adopt the standard sparsity-promoting
relaxation~\cite{Donoho2006,Candes2006} and minimize the $\ell_1$ norm of the
density \emph{amplitude} $\sqrt{\rho_i}$,
\begin{equation}
  \min_{\|\mathbf{c}\|_2=1}\;\sum_{i=1}^{N_{\mathrm{sites}}}
      \sqrt{\rho_i(\mathbf{c})} .
  \label{eq:l1_problem}
\end{equation}
The $\ell_1$ norm of the density itself is fixed by particle number,
$\sum_i\rho_i(\mathbf{c})=\Nb$, and carries no information.  Summing
$\sqrt{\rho_i}$ instead is a concave $\ell_{1/2}$ penalty on the density, which is
minimized by \emph{concentrating} the density on as few sites as possible, and at
one particle, where $\sqrt{\rho_i}=|\psi_i|$, it is the ordinary $\ell_1$ norm of
the amplitude (Sec.~\ref{sec:sp_limit}).  The unit-norm constraint makes the
problem nonconvex in the coordinates $\mathbf{c}$.

\subsection{IRLS iteration}
\label{sec:irls}

We approximate Eq.~\eqref{eq:l1_problem} by the $\veps$-smoothed objective
($\veps>0$)
\begin{equation}
  J_{\veps}(\mathbf{c}) = \sum_{i=1}^{N_{\mathrm{sites}}}
      \sqrt{\,\rho_i(\mathbf{c})+\veps^2\,}
  = \sum_i \sqrt{\,\mathbf{c}^{\dagger} M_i \mathbf{c}+\veps^2\,},
  \label{eq:objective}
\end{equation}
which converges to Eq.~\eqref{eq:l1_problem} as $\veps\to 0$.  This regularized
form and the reweighting below are standard for sparsity-promoting
objectives~\cite{Gorodnitsky1997,Hunter2004,Chartrand2008,Daubechies2010}.  We minimize
$J_{\veps}$ by majorization--minimization: for $x,x_0>0$ the concavity of
$\sqrt{\cdot}$ gives the tangent upper bound
$\sqrt{x}\le\tfrac{1}{2\sqrt{x_0}}(x+x_0)$.  Applying it to each term at the
current iterate $\mathbf{c}^{(k)}$ (with $x=\rho_i(\mathbf{c})+\veps^2$,
$x_0=\rho_i^{(k)}+\veps^2$), the only $\mathbf{c}$-dependent part of the
majorizer is the quadratic form $\tfrac12\,\mathbf{c}^{\dagger}G^{(k)}\mathbf{c}$
built from the weights and weighted Gram matrix
\begin{equation}
  w_i^{(k)} = \frac{1}{\sqrt{\rho_i^{(k)}+\veps^2}},
  \qquad
  G^{(k)} = \sum_i w_i^{(k)}\,M_i .
  \label{eq:gram_mb}
\end{equation}
Minimizing $\mathbf{c}^{\dagger}G^{(k)}\mathbf{c}$ subject to
$\|\mathbf{c}\|_2=1$ yields the next iterate $\mathbf{c}^{(k+1)}$ as the
eigenvector of the Hermitian PSD matrix $G^{(k)}$ with the \emph{smallest}
eigenvalue, so each step is a $d\times d$ Hermitian eigensolve.  Iterating
while annealing $\veps$ through a geometric schedule, with each converged state
seeding the next stage, drives the solution toward the sparsest-density state
(Appendix~\ref{sec:app_practical}).  Algorithm~\ref{alg:irls} summarizes the
routine.

\begin{center}
\refstepcounter{alg}\label{alg:irls}%
\begin{minipage}{0.98\columnwidth}
\rule{\linewidth}{0.8pt}\\[1.5pt]
\textbf{Algorithm~\thealg.}\ \ Density-IRLS (one seed $\to$ one state)\\[1pt]
\rule{\linewidth}{0.4pt}
\begin{algorithmic}[1]
\Require density matrices $\{M_i\}$, seed $\mathbf{c}$ with $\|\mathbf{c}\|_2=1$,
  schedule $\veps_0>\dots>\veps_{S-1}$
\For{$s=0,\dots,S-1$}
  \For{$\mathrm{iter}=1,\dots,\mathrm{max\_iter}$}
    \State $\rho_i \gets \max\!\bigl(\mathrm{Re}\,\mathbf{c}^{\dagger}M_i\mathbf{c},\,0\bigr)$
      \Comment{round-off clamp}
    \State $w_i \gets 1/\sqrt{\rho_i+\veps_s^2}$
    \State $G \gets \sum_i w_i M_i$,\quad $G\gets\tfrac12(G+G^{\dagger})$
    \State $\mathbf{c}_{\mathrm{new}} \gets$ smallest-eigenvector$(G)$
    \State $\mathbf{c}_{\mathrm{new}} \gets \textsc{align-phase}(\mathbf{c}_{\mathrm{new}},\mathbf{c})$
    \State \textbf{if} $\|\mathbf{c}_{\mathrm{new}}-\mathbf{c}\|<\mathrm{tol}$ \textbf{then break}
    \State $\mathbf{c} \gets \mathbf{c}_{\mathrm{new}}$
  \EndFor
\EndFor
\State \Return $\mathbf{c}$
\end{algorithmic}
\vspace{1pt}\rule{\linewidth}{0.8pt}
\end{minipage}
\end{center}

\subsection{Single-particle limit}
\label{sec:sp_limit}

At one particle the number operator is the site projector
$\hat n_i=\ket{i}\!\bra{i}$, so $M_i=Z^{\dagger}\ket{i}\!\bra{i}Z$ is rank one
and the density reduces to the squared amplitude,
\begin{equation}
  \rho_i(\mathbf{c}) = |(Z\mathbf{c})_i|^2 = |\psi_i|^2,
  \qquad \bm{\psi}=Z\mathbf{c} .
  \label{eq:reduction}
\end{equation}
The density $\ell_1$ then coincides with the ordinary $\ell_1$ norm of the
amplitude, $\sum_i\sqrt{\rho_i}=\|\bm{\psi}\|_1=\|Z\mathbf{c}\|_1$, so the
localization problem~\eqref{eq:l1_problem} becomes the constrained amplitude
minimization $\min_{\|\mathbf{c}\|_2=1}\|Z\mathbf{c}\|_1$ (the problem of finding
the sparsest vector in a linear subspace~\cite{Demanet2014,Qu2016}), whose finitely
supported minimizers are the compact localized states (CLS) of the flat band.
The reweighting~\eqref{eq:gram_mb} specializes to
\begin{equation}
  w_i^{(k)}=\frac{1}{\sqrt{|\psi_i^{(k)}|^2+\veps^2}},
  \label{eq:weights}
\end{equation}
\begin{equation}
  G^{(k)} = Z^{\dagger} W^{(k)} Z,
  \qquad
  W^{(k)}=\diag\bigl(w_1^{(k)},\dots,w_{N_{\mathrm{sites}}}^{(k)}\bigr) ,
  \label{eq:gram}
\end{equation}
so Algorithm~\ref{alg:irls} reduces \emph{term by term} to the single-particle
IRLS map for CLS extraction.  The identity is verified numerically in
Sec.~\ref{sec:sawtooth_sp}.

\subsection{Enumeration and completeness}
\label{sec:outputs}

One run returns one localized state, so enumerating inequivalent states requires
seeds that sample distinct basins of attraction.  We use the site-projected seed
\begin{equation}
  \mathbf{c}_j^{(0)}=Z^\dagger\ket{j}/\|Z^\dagger\ket{j}\|_2 ,
  \label{eq:seed}
\end{equation}
which concentrates initial weight near site~$j$.  In the many-body problem the
seeds are bare-site Fock configurations projected onto the manifold.  Whether the
recovered states span the subspace is a separate question, since not every flat
band admits a complete CLS basis~\cite{Bergman2008,Rhim2019,Ma2020}.  For $K$ distinct
converged states we form the coefficient matrix
\begin{equation}
  A=Z^\dagger\bigl[\ket{\psi_1}\cdots\ket{\psi_K}\bigr]
   =\bigl[\mathbf{c}_1\cdots\mathbf{c}_K\bigr]\in\mathbb{C}^{d\times K}
  \label{eq:A_matrix}
\end{equation}
and report the deficit $\Delta=d-r_{\mathrm{CLS}}$, with
$r_{\mathrm{CLS}}=\rank(A)$.  A deficit $\Delta=0$ means the recovered states span the full
subspace.

\section{Single-particle benchmarks}
\label{sec:sp_bench}

\subsection{Analytic example: the equilateral triangle}
\label{sec:ex_triangle}

Consider the tight-binding Hamiltonian on an equilateral triangle with uniform
hopping~$t$,
\begin{equation}
  H = t
  \begin{pmatrix}
    0 & 1 & 1 \\
    1 & 0 & 1 \\
    1 & 1 & 0
  \end{pmatrix}.
  \label{eq:tri_H}
\end{equation}
The eigenvalues are $2t$ (nondegenerate) and $-t$ (doubly degenerate), so
$E_0=-t$ defines a flat band with degeneracy $d=2$.  The degenerate eigenspace
is the plane orthogonal to $(1,1,1)^\top$, for which a standard orthonormal
basis is
\begin{equation}
  z_1=\frac{1}{\sqrt{2}}
  \begin{pmatrix} 1, -1, 0 \end{pmatrix}^{T},
  \qquad
  z_2=\frac{1}{\sqrt{6}}
  \begin{pmatrix} 1, 1, -2 \end{pmatrix}^{T}.
  \label{eq:tri_Z}
\end{equation}

Writing $\mathbf{c}=(\cos\theta,\sin\theta)^\top$, the physical-space amplitudes
are
\begin{equation}
  Z\mathbf{c}=
  \begin{pmatrix}
    \cos\theta/\sqrt{2}+\sin\theta/\sqrt{6} \\[2pt]
    -\cos\theta/\sqrt{2}+\sin\theta/\sqrt{6} \\[2pt]
    -2\sin\theta/\sqrt{6}
  \end{pmatrix}.
  \label{eq:tri_psi}
\end{equation}
Setting each component to zero yields three compact localized states, related by
the $C_3$ symmetry of the Hamiltonian (Table~\ref{tab:tri_cls}).
\begin{table}[h]
  \caption{Compact localized states of the equilateral-triangle flat band.  All
  three are related by $C_3$ symmetry and have $\|\bm{\psi}\|_1=\sqrt{2}$.}
  \label{tab:tri_cls}
  \begin{ruledtabular}
    \begin{tabular}{cccc}
      State & $\theta$ & $\bm{\psi}$ & Support \\
      $\bm{\psi}_1$ & $0$       & $(1,-1,0)^\top/\sqrt{2}$  & $\{1,2\}$ \\
      $\bm{\psi}_2$ & $\pi/3$   & $(1,0,-1)^\top/\sqrt{2}$  & $\{1,3\}$ \\
      $\bm{\psi}_3$ & $-\pi/3$  & $(0,1,-1)^\top/\sqrt{2}$  & $\{2,3\}$ \\
    \end{tabular}
  \end{ruledtabular}
\end{table}
The $\ell_1$ norm $\sqrt{2}$ is the global minimum of the constrained $\ell_1$
objective over the subspace.  Since $d=2$, any two of them span $\mathcal{V}$,
giving $r_{\mathrm{CLS}}=2$ and $\Delta=0$.

With $\bm{\psi}^{(k)}=Z\mathbf{c}^{(k)}$ and weights
$w_i=(|\psi_i^{(k)}|^2+\veps^2)^{-1/2}$, the weighted Gram matrix evaluates to
\begin{equation}
  G^{(k)}=
  \begin{pmatrix}
    \dfrac{w_1+w_2}{2}
    & \dfrac{w_1-w_2}{2\sqrt{3}} \\[8pt]
    \dfrac{w_1-w_2}{2\sqrt{3}}
    & \dfrac{w_1+w_2+4w_3}{6}
  \end{pmatrix}.
  \label{eq:tri_gram}
\end{equation}
The partially overlapping supports of the three CLS in
Table~\ref{tab:tri_cls}, where each pair shares exactly one site, couple the two
coefficients through the off-diagonal element
$G_{12}=(w_1-w_2)/(2\sqrt{3})$, which vanishes only when
$|\psi_1^{(k)}|=|\psi_2^{(k)}|$.

\begin{figure}[t]
  \centering
  \includegraphics[width=\columnwidth]{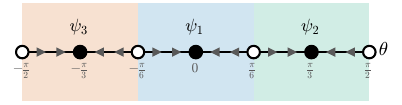}
  \caption{One-dimensional flow diagram of the IRLS map on the coefficient
  angle~$\theta$.  Filled circles mark the three stable fixed points (compact
  localized states $\bm{\psi}_{1,2,3}$), and open circles mark the unstable fixed
  points at the basin boundaries $\theta=\pm\pi/6$ and $\theta=\pm\pi/2$
  (identified).  Arrows indicate the direction of iteration within each basin.}
  \label{fig:rgflow}
\end{figure}

Since $\mathbf{c}$ and $-\mathbf{c}$ represent the same physical state, distinct
coefficient vectors live on the half-circle $\theta\in(-\pi/2,\pi/2]$.  The
$C_3$ symmetry partitions this domain into three equal basins, each subtending
$\pi/3$: seeds with $\theta\in(-\pi/6,\pi/6)$ converge to $\bm{\psi}_1$, those
with $\theta\in(\pi/6,\pi/2)$ converge to $\bm{\psi}_2$, and those with
$\theta\in(-\pi/2,-\pi/6)$ converge to $\bm{\psi}_3$.  The basin boundaries
$\theta=\pm\pi/6$ and $\theta=\pi/2$ are the angles at which two of the three
amplitudes $|\psi_i|$ coincide, and symmetry forces $G_{12}=0$ there
[cf.~Eq.~\eqref{eq:tri_gram}], locking the eigenvectors and making those seeds
fixed points of the IRLS map that are \emph{not} compact.  Any perturbation
breaks the amplitude degeneracy and drives the iteration toward the nearest CLS.
A single IRLS run therefore returns only one compact state, and enumeration of
all CLS requires seeds spanning different basins.  Figure~\ref{fig:rgflow}
summarizes the basin structure as a one-dimensional flow diagram of the IRLS
map.

Within a basin the smallest amplitude receives the largest weight and is driven
to zero.  Seeded at $\theta^{(0)}=\pi/12$, for example, the iteration reaches
$\bm{\psi}_1$ within three steps, with the $\ell_1$ norm decreasing monotonically
to $\sqrt{2}$.

\subsection{Beyond compact support: the lowest Hofstadter subband}
\label{sec:hofstadter}

The triangle CLS are known in advance and have finite support.  A qualitatively
different test is a subspace that contains no compact states at all.  The Landau
levels of the quantum Hall problem are macroscopically degenerate, and their most
localized states are the coherent states~\cite{Perelomov1971,Bargmann1971}:
Gaussian wavepackets centered on guiding-center positions.  Their lattice analog
is the lowest magnetic subband of the Hofstadter model~\cite{Hofstadter1976},
\begin{equation}
  H_{\mathrm{H}} = -t\sum_{x,y}\Bigl(c^{\dagger}_{x,y}c_{x+1,y}
    + e^{2\pi i\alpha x}\,c^{\dagger}_{x,y}c_{x,y+1} + \mathrm{h.c.}\Bigr),
  \label{eq:hofstadter}
\end{equation}
written in Landau gauge with flux $\alpha=p/q$ per plaquette on an
$N_x\times N_y$ torus (the wrap-around $x$ bond carries the compensating phase
required by periodicity).  The spectrum splits into $q$ magnetic subbands of
$N_\phi=N_xN_y\,p/q$ states each, and we take $\mathcal{V}$ to be the lowest one,
with orthonormal basis $Z\in\mathbb{C}^{N_xN_y\times N_\phi}$.  This subband is
only \emph{nearly} flat: its bandwidth falls from $0.22\,t$ at $\alpha=1/4$ to
$\sim10^{-7}\,t$ at $\alpha=1/16$.  Because it carries a nonzero Chern number, it
admits no exponentially localized orthonormal Wannier
basis~\cite{Thouless1984,Brouder2007}, and a band of this kind cannot be made
exactly flat with strictly local hopping~\cite{Chen2014}, so it contains no compact
states.  It is therefore a single-particle instance of the
quasi-degenerate case discussed in Sec.~\ref{sec:method}: the recovered states are
maximally localized representatives of the subband rather than exact eigenstates.
At one particle Algorithm~\ref{alg:irls} is the amplitude IRLS of
Sec.~\ref{sec:sp_limit}, applied here without modification to complex
coefficients (Appendix~\ref{sec:app_complex}).

\begin{figure}[t]
  \centering
  \includegraphics[width=\columnwidth]{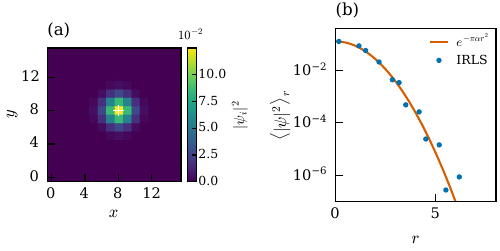}
  \caption{IRLS in the lowest Hofstadter subband.
  (a)~Density $|\psi_i|^2$ of a site-projected IRLS state on a $16\times16$ torus
  at $\alpha=1/8$ ($N_\phi=32$), with the cross marking the seed site.
  (b)~Radially binned density (circles) compared with the lowest-Landau-level
  envelope $|\psi(0)|^2e^{-\pi\alpha r^2}$ (line).}
  \label{fig:hofstadter}
\end{figure}

\paragraph{Coherent-state wavepackets.}
Seeded from a site-projected state at $(x_0,y_0)$ [Eq.~\eqref{eq:seed}], the
iteration converges to a wavepacket peaked at $(x_0,y_0)$.  Unlike a CLS, the
converged state is nonzero on every lattice site, but its density decays as a
Gaussian away from the peak.  Figure~\ref{fig:hofstadter}(a) shows the density on
a $16\times16$ torus at $\alpha=1/8$ ($N_\phi=32$), and
Fig.~\ref{fig:hofstadter}(b) compares its radially binned profile with the
lowest-Landau-level envelope $e^{-\pi\alpha r^2}$.  The $\ell_1$-minimizing
states of the subband are thus coherent states, recovered without assuming their
functional form.  Table~\ref{tab:gaussian_width} makes the comparison
quantitative: the spatial variance
$\sigma^2_{\mathrm{IRLS}}=\sum_i|\psi_i|^2 d_i^2$, with $d_i$ the torus distance
from the peak, approaches the continuum value
$\sigma^2_{\mathrm{LLL}}=1/(\pi\alpha)$ as $\alpha\to0$, from $6.5\%$ above it at
$\alpha=1/4$ to $0.1\%$ at $\alpha=1/16$.

\begin{table}[t]
  \caption{IRLS states in the lowest Hofstadter subband.  The spatial variance is
  compared with the lowest-Landau-level value $\sigma^2_{\mathrm{LLL}}=1/(\pi\alpha)$,
  and the converged $\ell_1$ norm with the continuum coherent-state value
  $2/\sqrt{\alpha}$.  Each row averages over $N_\phi$ von~Neumann-seeded states.}
  \label{tab:gaussian_width}
  \begin{ruledtabular}
    \begin{tabular}{lcccccc}
      $N_x{\times}N_y$ & $\alpha$ & $N_\phi$ &
      $\sigma^2_{\mathrm{LLL}}$ & $\sigma^2_{\mathrm{IRLS}}$ &
      $\|\bm{\psi}\|_1$ & $2/\sqrt{\alpha}$ \\
      $8\times 8$   & $1/4$  & 16 & 1.27 & 1.36 & 4.05 & 4.00 \\
      $12\times 12$ & $1/6$  & 24 & 1.91 & 1.94 & 4.91 & 4.90 \\
      $16\times 16$ & $1/8$  & 32 & 2.55 & 2.56 & 5.66 & 5.66 \\
      $20\times 20$ & $1/10$ & 40 & 3.18 & 3.19 & 6.32 & 6.32 \\
      $24\times 24$ & $1/12$ & 48 & 3.82 & 3.83 & 6.93 & 6.93 \\
      $32\times 32$ & $1/16$ & 64 & 5.09 & 5.10 & 8.00 & 8.00 \\
    \end{tabular}
  \end{ruledtabular}
\end{table}

The converged $\ell_1$ norm gives a second, independent check.  For the
normalized continuum coherent state $|\psi(r)|^2=\alpha\,e^{-\pi\alpha r^2}$ one has
$\sum_i|\psi_i|\simeq\int d^2r\,\sqrt{\alpha}\,e^{-\pi\alpha r^2/2}=2/\sqrt{\alpha}$,
and the IRLS values match it to $1.3\%$ at $\alpha=1/4$ and to three digits for
$\alpha\le1/8$ (Table~\ref{tab:gaussian_width}).  The norm is set by the magnetic length rather
than by a finite support, in contrast with the size-independent value $\sqrt{2}$ of
the triangle CLS: it distinguishes Gaussian from compact localization.

\paragraph{Basins and completeness.}
The basin structure also differs qualitatively from the flat-band case.  The
triangle has three discrete basins (Fig.~\ref{fig:rgflow}), whereas in the Hofstadter
subband every lattice position is an attractor, and a site-projected seed at
$(x_0,y_0)$ returns a wavepacket centered there.  Seeding at the $N_\phi$ sites of
a von~Neumann lattice~\cite{Zak1967,Boon1978} with spacing $(q,1)$ and assembling the
coefficient matrix~\eqref{eq:A_matrix} gives $r_{\mathrm{CLS}}=N_\phi$ and
$\Delta=0$ for every size in Table~\ref{tab:gaussian_width}: the recovered
wavepackets span the subband.  This is consistent with the Chern obstruction
because the wavepackets are not mutually orthogonal.

\subsection{Sawtooth flat band}
\label{sec:sawtooth_sp}

\begin{figure}[t]
  \centering
  \includegraphics[width=\columnwidth]{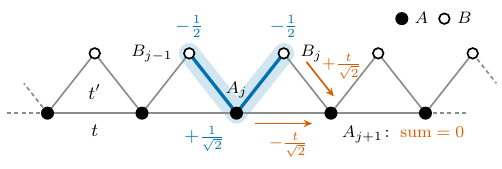}
  \caption{Sawtooth lattice at the flat-band point $t'=\sqrt{2}\,|t|$.  $A$ sites
  (filled) lie on the chain, coupled by $t$.  Each $B$ site (open) couples to its
  two neighboring $A$ sites by $t'$, and there is no $B$--$B$ bond.  Dashed stubs
  indicate the periodic continuation.  The shaded three-site $V$-CLS $\ket{V_j}$
  [Eq.~\eqref{eq:Vcls}] is drawn for $t>0$ ($s=+1$), with sign-resolved amplitudes
  $(1/\sqrt{2},-1/2,-1/2)$ on $(A_j,B_{j-1},B_j)$ and weights
  $|w|^2=(\tfrac12,\tfrac14,\tfrac14)$.  For $t<0$ the $B$ amplitudes become
  $+1/2$.  Arrows: the two hops from the CLS onto the neighboring site $A_{j+1}$,
  $-t/\sqrt{2}$ from $A_j$ and $+t/\sqrt{2}$ from $B_j$, cancel (likewise on
  $A_{j-1}$), which confines the state to three sites.  Single-particle IRLS
  returns exactly these amplitudes.}
  \label{fig:sawtooth}
\end{figure}

We close the single-particle benchmarks with an exact flat band on a lattice,
one that will also carry the interacting problem of
Sec.~\ref{sec:sawtooth_mb}: the sawtooth (or
$\Delta$) chain~\cite{Tasaki1992,Huber2010}.  Each unit cell $j$ contains an $A$ site on a chain
(nearest-neighbor hopping $t$) and a $B$ site coupled to the two neighboring $A$
sites (hopping $t'$).  The single-particle Hamiltonian on $N$ cells with periodic
boundaries is
\begin{equation}
  H_0 = -t\sum_{j} b^{\dagger}_{A,j} b_{A,j+1}
        -t'\sum_{j} b^{\dagger}_{B,j}\bigl(b_{A,j}+b_{A,j+1}\bigr) + \mathrm{h.c.}
  \label{eq:sawtooth_H0}
\end{equation}
At the flat-band point $t'=\sqrt{2}\,|t|$ one band collapses to the energy
$\Efb=t'^2/t=2t$, which lies at the bottom of the spectrum for $t<0$ and at the
top for $t>0$.  The other band is dispersive, $E_{\mathrm{disp}}(k)=-t(2+2\cos k)$,
and is separated from the flat band by a gap $2|t|$.  The flat band is $N$-fold
degenerate and is spanned by $V$-shaped CLS.  The CLS centered on cell $j$
occupies three sites,
\begin{equation}
  \ket{V_j} \propto
  \sqrt{2}\,b^{\dagger}_{A,j}
  - s\,\bigl(b^{\dagger}_{B,j-1} + b^{\dagger}_{B,j}\bigr),
  \qquad s=\operatorname{sgn}t,
  \label{eq:Vcls}
\end{equation}
where the relative sign $s$ enforces destructive interference on the neighboring
$A$ sites: on $A_{j+1}$ the amplitude arriving from $A_j$, $-t/\sqrt{2}$, cancels
the one arriving from the shared $B_j$, $s\,t'/2=t/\sqrt{2}$ (likewise on
$A_{j-1}$).  The normalized amplitudes on $(A_j,B_{j-1},B_j)$ are
$(1/\sqrt{2},-s/2,-s/2)$, with sign-independent site weights
$|w|^2=(\tfrac12,\tfrac14,\tfrac14)$.  Figure~\ref{fig:sawtooth} shows the
lattice and one such $V$-CLS for $t>0$.

Running the IRLS algorithm of Sec.~\ref{sec:irls} from site-projected seeds
[Eq.~\eqref{eq:seed}] on the flat-band null space recovers these states without
prior knowledge of their structure.  For $N=8$ cells ($d=8$) and
$t=1$ every seed converges to a three-site $V$-CLS with amplitudes
$(1/\sqrt{2},-1/2,-1/2)$ to machine precision (eigenstate residual
$\|H_0\psi-\Efb\psi\|\sim10^{-14}$).  Assembling the coefficient matrix
[Eq.~\eqref{eq:A_matrix}] from the eight distinct converged states gives
$r_{\mathrm{CLS}}=8$ and deficit $\Delta=0$: the $V$-CLS form a
complete basis for the flat band.

The same three-site $V$-CLS reappear as the $\Nb=1$ limit of the many-body
density-IRLS routine: seeding Algorithm~\ref{alg:irls} on the one-boson sector
of the model below recovers a single $V$-CLS, which is a flat-band eigenstate
($\|H\psi-\Efb\psi\|<10^{-9}$) and coincides with the single-particle output up
to a phase ($|\braket{\psi_{\ell_1}}{\psi_{\mathrm{dens}}}|=1-O(10^{-6})$).  This
confirms the exact reduction of Eq.~\eqref{eq:reduction}.

\section{Interacting sawtooth Bose--Hubbard model}
\label{sec:sawtooth_mb}

We now add identical bosons with on-site repulsion to the sawtooth flat
band~\cite{Huber2010,Phillips2015,Orso2022},
\begin{equation}
  H = H_0 + \frac{U}{2}\sum_i \hat n_i(\hat n_i-1),
  \label{eq:sawtooth_BH}
\end{equation}
and study it by full exact diagonalization (ED) of the bare Hamiltonian in the
fixed-particle-number Fock space, with no projection onto the flat band.  We
take $t=-1$, $t'=\sqrt2$, $U=1$, and $\Nb=2$ on a ring of $N=6$ cells or
$\Nb=3$ on a ring of $N=12$ cells, so the flat band sits at the bottom of the spectrum,
$\Efb=-2$, separated by a gap of $2$ from the dispersive band
$E_{\mathrm{disp}}(k)=2+2\cos k\in[0,4]$.

\paragraph{Expected hierarchy.}
For $\Nb$ bosons the flat-band kinetic energy is pinned at $\Nb\Efb$ across the
entire flat-band sector, so the interaction alone splits the configurations
according to how strongly the occupied $V$-CLS overlap.  Two bosons on a single
CLS (a \emph{double}) and two CLS sharing one $B$ site (\emph{adjacent}) carry
interaction energies estimated from the CLS weights~\eqref{eq:Vcls},
\begin{align}
  V_{\mathrm{large}} &= \frac{U}{2}\sum_i\langle\hat n_i(\hat n_i-1)\rangle_{\ket{2_j}}
     = U\sum_i|w_i|^4 = \tfrac{3}{8}U,
     \label{eq:Vlarge}\\
  V_{\mathrm{small}} &= \frac{U}{2}\sum_i\langle\hat n_i(\hat n_i-1)\rangle_{\ket{V_jV_{j+1}}}
     = \frac{2U\,|w_{\text{s}}|^4}{1+|w_{\text{s}}|^4} = \tfrac{2}{17}U,
     \label{eq:Vsmall}
\end{align}
where $|w_{\text{s}}|^2=\tfrac14$ is the weight on the shared $B$ site.  The factor
$2$ is bosonic exchange, and the denominator normalizes the two-boson state,
because neighboring CLS overlap, $\braket{V_j}{V_{j+1}}=|w_{\text{s}}|^2$.  Two CLS on disjoint cells (\emph{far}) share no site and have zero interaction
energy.  The corresponding site-density supports are: double $=3$ (one $V$),
adjacent $=5$ (two $V$ sharing one site, $3+3-1$), and far $=6$ (two disjoint
$V$, $3+3$).  Establishing this $3<5<6$ hierarchy from the bare ED spectrum is
the goal of the density-IRLS analysis.

\subsection{Bare spectrum and the flat-band sector}
\label{sec:mb_spectrum}

\begin{figure}[t]
  \centering
  \includegraphics[width=\columnwidth]{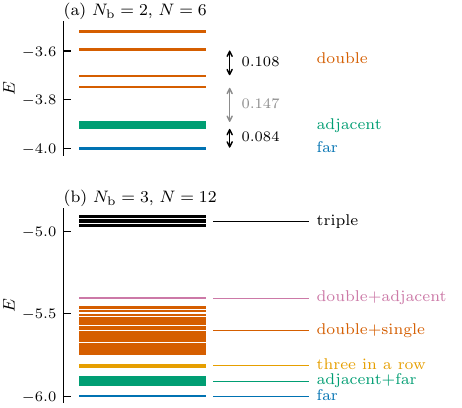}
  \caption{Flat-band sector of the bare-ED spectrum of the sawtooth Bose--Hubbard
  model, with levels colored by interaction cluster.  The mixed sector, in which
  one boson occupies the dispersive band, lies above each panel.  (a)~$\Nb=2$ on
  the $N=6$ ring: the flat-band sector splits into far ($\Dmb=9$, exactly
  degenerate), adjacent ($\Dmb=6$), and double ($\Dmb=6$) clusters.  Arrows mark the gaps compared in
  Sec.~\ref{sec:bands}: on this short ring the level spacing inside the double
  band still exceeds the far$\to$adjacent gap, while the adjacent$\to$double gap
  (gray) is the largest in the excited sector.  (b)~$\Nb=3$ on the $N=12$ ring, split at every gap
  larger than $0.04$ into six clusters, labeled by the configuration class that
  density-IRLS recovers in each (Sec.~\ref{sec:three_bosons}).  From bottom to
  top their dimensions are $\Dmb=112$, $96$, $12$, $120$, $12$, and $12$.}
  \label{fig:spectrum}
\end{figure}

Figure~\ref{fig:spectrum}(a) shows the low bare spectrum for $\Nb=2$.  The
kinetic energy certifies flat-band character: $\langle H_{\mathrm{kin}}\rangle$
equals $\Nb\Efb=-4$ exactly in the far manifold and stays within $0.05$ of it in
the adjacent and double clusters, far from the value $-2$ of the mixed sector, in
which one boson is promoted to the dispersive band.  A gap of $1.52$ separates the
two sectors.  The $21$ flat-band two-boson states split as $9$ (far) $+\,6$
(adjacent) $+\,6$ (double), the number of ways to place two bosons on six CLS in
each arrangement.  Figure~\ref{fig:spectrum}(b) shows the
corresponding structure for $\Nb=3$ on the $N=12$ ring
(Sec.~\ref{sec:three_bosons}).

\subsection{Interaction bands on a finite ring}
\label{sec:bands}

The estimates~\eqref{eq:Vlarge}--\eqref{eq:Vsmall} keep only the diagonal part of
the interaction in the CLS basis.  Only the far manifold is exactly degenerate:
every far Fock state has all occupations $\le1$, so
$\hat n_i(\hat n_i-1)\ket{\text{far}}=0$ and the interaction annihilates it.  The
adjacent and double configurations are built from overlapping, non-orthogonal
CLS, and the interaction also moves an overlapping pair along the chain.  Each
therefore forms a pair band with one level per pair momentum, whose eigenstates
extend over the whole ring.  This is the expected spectrum of interacting
particles on a translation-invariant chain.  The band centers still follow the
overlap estimates, which use only the CLS weights. Density-IRLS then recovers the
localized configurations as superpositions within each band.

Because the band eigenstates extend over the ring, the spectrum resolves the
bands only once the ring is long compared with them.  A band of fixed width holds
$N$ levels, so its level spacing falls as $1/N$, whereas the gaps between bands
converge.  On the $N=6$ ring the spacing is still comparable to the band gaps.
The largest gap inside the double band ($0.108$) exceeds the far$\to$adjacent gap
($0.084$), so no single tolerance groups all three clusters
[Fig.~\ref{fig:spectrum}(a)].  A momentum-resolved ED of rings up to $N=40$ shows
that the far$\to$adjacent and adjacent$\to$double gaps settle at $0.082$ and
$0.146$, while the largest gap inside the double band closes as
${\approx}\,0.7/N$ and falls below $0.082$ from $N=9$ on.  A single tolerance
therefore separates the three clusters on every ring with $N\ge9$.

\paragraph{Grouping on the six-cell ring.}
On the $N=6$ ring we use the spectrum in two steps.  The exactly degenerate far
manifold is read directly from the gaps, and the remaining flat-band states split
at their largest gap, the adjacent$\to$double boundary ($0.147$), into the
adjacent and double clusters.  Each cluster is
then handed to density-IRLS as a manifold $\Zmb$.  On larger rings a single
tolerance does the same job, as we show for three bosons in
Sec.~\ref{sec:three_bosons}.

\subsection{Density-IRLS recovery of the support hierarchy}
\label{sec:recovery}

\begin{figure}[t]
  \centering
  \includegraphics[width=\columnwidth]{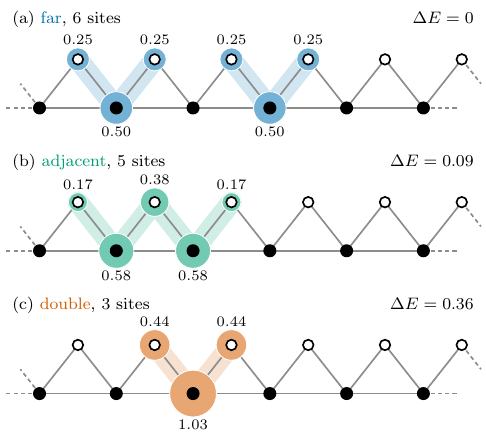}
  \caption{Support hierarchy for $\Nb=2$ on the $N=6$ ring, drawn as in
  Fig.~\ref{fig:sawtooth}.  Disks mark the occupied sites ($\rho_i>0.1$ boson),
  with area proportional to the converged one-body density $\rho_i$ (annotated),
  and shaded bands mark the occupied $V$-CLS.  Supports shrink from (a)~far ($6$
  sites, two disjoint $V$-CLS) to (b)~adjacent ($5$ sites, two $V$-CLS sharing one
  $B$ site) to (c)~double ($3$ sites, two bosons on a single $V$-CLS).  $\Delta E$ is
  the cluster-mean energy above the far manifold, in units of $U$.}
  \label{fig:support}
\end{figure}

Treating each cluster as the manifold $\Zmb$ gives density-IRLS enough freedom to
localize.  Seeds are bare-site Fock configurations projected onto the cluster,
i.e.\ the rows of $\Zmb$ (seeds with negligible projection are skipped), and one
IRLS run returns one state.  Because the excited clusters are not \emph{exactly}
degenerate, the recovered states carry a few-percent density leakage onto
neighboring sites.  A dominant-occupation threshold $\rho_i>0.1$ boson separates
the occupied sites from this leakage, because the smallest occupied density
($0.17$) lies well above the largest leakage ($0.04$).
The supports of the far, adjacent, and double representatives are therefore $6$,
$5$, and $3$ sites.  The far state is exactly two disjoint $V$-CLS, with weights
$(\tfrac12,\tfrac14,\tfrac14)$ on each, and its empty sites sit at machine zero
because the far manifold is exactly degenerate.  Figure~\ref{fig:support} draws
the three representatives on the lattice.

Running one IRLS solve per projected Fock seed reproduces the full hierarchy.
Every seed converges to a single configuration of its cluster: one of the $9$ far
pairs, the $6$ adjacent pairs, or the $6$ doubly occupied CLS.  The number of
distinct configurations recovered therefore equals $\Dmb$ in each cluster.

\subsection{Three bosons}
\label{sec:three_bosons}

\begin{figure*}[t]
  \centering
  \includegraphics[width=\textwidth]{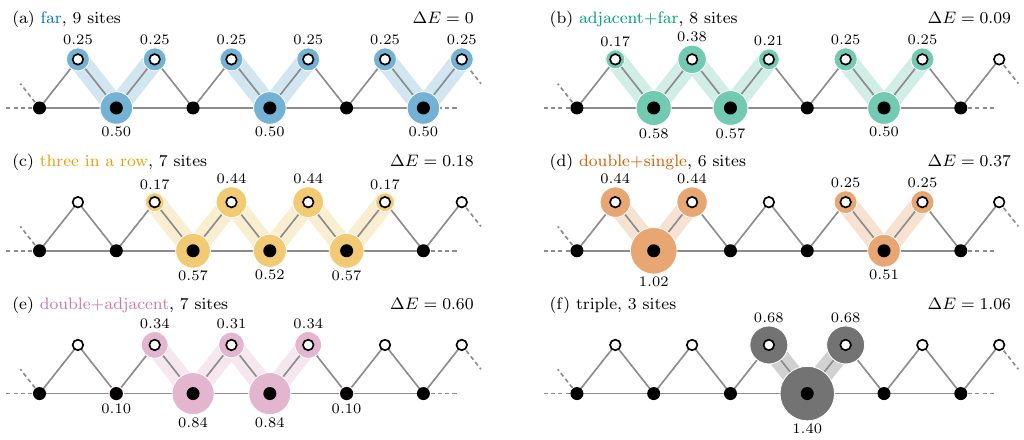}
  \caption{Configuration classes for $\Nb=3$ on the $N=12$ ring, one converged
  density-IRLS state per cluster of Fig.~\ref{fig:spectrum}(b), drawn as in
  Fig.~\ref{fig:support} on a six-cell window of the ring.  Disks mark the
  occupied sites ($\rho_i>0.1$ boson), with area proportional to $\rho_i$
  (annotated), and shaded bands mark the occupied $V$-CLS.  (a)~Far: three
  disjoint $V$-CLS.  (b)~Adjacent${+}$far: an adjacent pair and a third CLS two
  cells away.  (c)~Three in a row.  (d)~Double${+}$single: a doubly occupied CLS
  and a single CLS three cells away.  (e)~Double${+}$adjacent: three bosons on two
  adjacent CLS, with a $0.10$ tail on the two flanking $A$ sites.  (f)~Triple: all
  three bosons on one CLS.  $\Delta E$ is the cluster-mean energy above the far
  manifold, in units of $U$.}
  \label{fig:support_nb3}
\end{figure*}

For $\Nb=3$ we move to the $N=12$ ring, long enough for a single tolerance to
resolve the bands (Sec.~\ref{sec:bands}).  The kinetic energy is pinned at
$3\Efb=-6$ across a flat-band sector of $364$ states, and splitting this sector at
every gap larger than $\tau=0.04$ gives six clusters
[Fig.~\ref{fig:spectrum}(b)].  The tolerance is not delicate: every gap inside a
cluster is below $0.025$ and every gap between clusters above $0.053$, and the
momentum-resolved scan gives a working window for every $N\ge7$.  Seeds are again
the projected Fock states, one per translation orbit.

Figure~\ref{fig:support_nb3} draws one converged state from each cluster.  Every
converged state is a single configuration, and five of the six clusters return a
single configuration class.  Their dimensions equal the number of placements of
three CLS on the ring in that arrangement: $N(N-4)(N-5)/6=112$ far,
$N(N-4)=96$ adjacent${+}$far, and $N=12$ each for three in a row and triple.
In the exactly degenerate far manifold the seeds recover all $10$ inequivalent
placements of three disjoint CLS, with empty sites at machine zero, and in the
adjacent${+}$far cluster all $8$ inequivalent positions of the third CLS.  The
double${+}$single cluster is the exception.  It holds both a double with the third
boson three to six cells away (six sites) and the three bosons spread over two
adjacent CLS (five sites).  The same adjacent arrangement, at higher energy, makes
up the double${+}$adjacent cluster, with a weak tail on the two flanking $A$ sites
[Fig.~\ref{fig:support_nb3}(e)].  Together the two clusters hold the $N(N-3)$
double${+}$far and $2N$ double${+}$adjacent placements.  Apart from the double${+}$adjacent tail, the smallest
occupied density ($0.17$) again lies well above the largest leakage ($0.07$).  The support sizes $9>8>7>6>5>3$
order the classes as the two-boson hierarchy $6>5>3$ does, which shows that
density-IRLS resolves the configuration classes of a three-body flat-band
sector once the ring is large enough for the clusters to separate.

\section{Fractional Chern insulator at \texorpdfstring{$\nu=1/3$}{nu=1/3}}
\label{sec:fci}

The sawtooth manifolds are degenerate because localized configurations do not
interact.  Topological degeneracy is different in kind: the ground states of a
fractional quantum Hall liquid on a torus are degenerate because of topological
order, and no local measurement tells them apart~\cite{Wen1990}.  As a test of
this opposite limit we place spinless fermions at filling $\nu=1/3$ of the lowest
Hofstadter subband of Sec.~\ref{sec:hofstadter}, a lattice realization of the
Laughlin state~\cite{Laughlin1983,Sorensen2005} and a fractional Chern
insulator~\cite{Neupert2011,Sheng2011,Regnault2011}.

We take the Hamiltonian~\eqref{eq:hofstadter} with $t=1$ on a square
$N_\phi\times N_\phi$ torus with flux $\alpha=1/N_\phi$, so that the lowest subband
holds $N_\phi$ exactly degenerate orbitals $\phi_k$, well separated from the next
subband.  The fermions repel with strength $V=1$ on nearest-neighbor bonds, and
the Hamiltonian projected onto the lowest subband is diagonalized exactly for
$N_e=4$ and $5$.  Density-IRLS needs only the projected density operators
$P\hat n_iP=\sum_{kl}\phi_k^*(i)\phi_l(i)\,a_k^\dagger a_l$, which give the
matrices $M_i=\Zmb^\dagger P\hat n_iP\,\Zmb$ of Eq.~\eqref{eq:Mdef}, and we run it
from $60$ random seeds on each manifold.

At $N_\phi=3N_e$ the ground state is threefold degenerate to machine precision,
the torus degeneracy of the Laughlin state~\cite{Haldane1985}, and separated from
the next level by a gap of about $0.005$.  With one extra flux quantum,
$N_\phi=3N_e+1$, a gap of the same size sits above $13$ ($N_e=4$) and $16$
($N_e=5$) states at zero energy.  These are the numbers of ways to
place $N_e$ particles on a ring of $N_\phi$ orbitals with at least two empty
orbitals between neighbors, $N_\phi\binom{N_\phi-2N_e}{N_e}/(N_\phi-2N_e)$, the
counting of Laughlin quasihole states, so for these sizes the nearest-neighbor
repulsion acts as an exact parent Hamiltonian, like the Haldane pseudopotential
$V_1$~\cite{Haldane1983}.

\begin{figure}[t]
  \centering
  \includegraphics[width=\columnwidth]{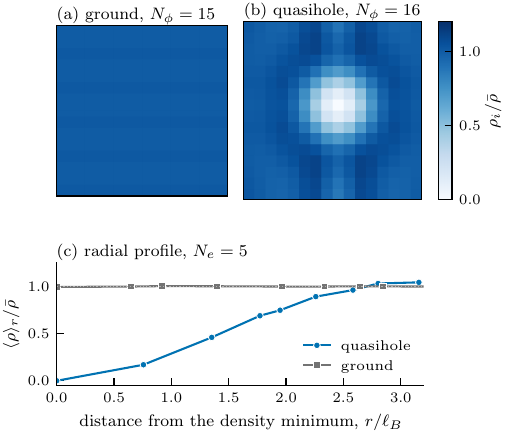}
  \caption{Density-IRLS on $\nu=1/3$ fractional-Chern-insulator manifolds
  ($N_\phi\times N_\phi$ torus, flux $1/N_\phi$, $N_e=5$).  (a)~Lowest-objective
  state in the threefold ground manifold ($N_\phi=15$): the density is uniform to
  within $1.2\%$.  (b)~Same in the $16$-dimensional quasihole manifold
  ($N_\phi=16$), recentered on the density minimum: a single quasihole.  Densities
  are in units of the liquid density $\bar\rho=\nu\alpha$.  (c)~Azimuthally averaged
  density around the density minimum against distance in magnetic lengths
  $\ell_B=(2\pi\alpha)^{-1/2}$.}
  \label{fig:fqh}
\end{figure}

The two manifolds respond to density-IRLS in opposite ways
(Fig.~\ref{fig:fqh}).  In the ground manifold the matrices $M_i$ are close to
multiples of the identity, $\|M_i-\bar\rho_i\mathbb{1}\|\le\delta\,\bar\rho$ with
$\delta=0.056$ ($N_e=4$) and $0.016$ ($N_e=5$), so every state in the manifold
has nearly the same density, and more so on the larger torus.  The converged
states are accordingly uniform to within $\delta$, and their objective differs
from that of a uniform density by at most $10^{-4}$ in relative terms:
density-IRLS finds nothing to localize, as local indistinguishability requires.

In the quasihole manifold at $N_e=5$ every seed converges to the same objective
value and to a state with a single, isotropic density dip
[Fig.~\ref{fig:fqh}(b)].  The density vanishes at its center, recovers over about
$2.5\,\ell_B$, and slightly overshoots beyond [Fig.~\ref{fig:fqh}(c)], so the
missing charge, fixed at $e/3$ by flux counting, is concentrated in one Laughlin
quasihole.  The same state follows from pinning: minimizing the density on a
single site within the manifold reaches the converged objective to a relative
$10^{-5}$.  On the smaller $13\times13$ torus ($N_e=4$) the minimizer is instead
a stripe that wraps around the torus, lower than a pinned point-like quasihole by
only $0.1\%$ in objective.  This is the finite-size limit met in the sawtooth
chain, now set by the size of the quasihole.  A square torus is
$\sqrt{2\pi N_\phi}\,\ell_B$ across, $9\,\ell_B$ at $N_e=4$ and $10\,\ell_B$ at
$N_e=5$, so a quasihole about $5\,\ell_B$ in diameter fills much of the smaller
torus, and spreading its charge deficit around one cycle costs almost nothing.
On elongated tori with a circumference of $8\,\ell_B$ the stripe wins at both
sizes.  The stripes therefore mark a torus too small to hold a localized
quasihole rather than a property of the liquid.  The objective that recovers
compact configurations in the sawtooth chain thus returns a uniform density on a
topologically degenerate manifold and, once the torus is large compared with a
quasihole, localizes the fractionally charged excitations of the liquid, the
many-body counterpart of the coherent states of Sec.~\ref{sec:hofstadter}.

\section{Discussion and Outlook}
\label{sec:discussion}

The constrained $\ell_1$ minimization gives one route to maximally localized
states in single- and many-body degenerate subspaces, and the two are joined by an
exact identity: at one particle the matrices $M_i$ become rank-one site
projectors and Algorithm~\ref{alg:irls} reduces to the single-particle Gram
iteration.  The output of the algorithm also tells compact from Gaussian
localization.  The converged $\ell_1$ norm is the size-independent $\sqrt{2}$ for
the triangle CLS but grows as $2/\sqrt{\alpha}$ with the magnetic length for the
Hofstadter coherent states, and the basins of attraction are discrete in the flat
band but form a continuous family, one per lattice position, in the magnetic
subband.  In the interacting problem the same iteration, applied to the one-body
density, recovers the localized configurations hidden inside the delocalized
superpositions that ED returns within each degenerate manifold.

In the interacting chain only the far manifold is exactly degenerate.  The
other configurations form pair and three-body bands whose eigenstates extend over
the ring, as expected for interacting particles on a translation-invariant chain,
and whose centers follow the CLS-overlap estimates.  Grouping the spectrum by its
gaps therefore needs a ring long compared with these bands, so that the level
spacing inside a band, which falls as $1/N$, drops below the gaps between bands.
For two bosons six cells suffice once the exactly degenerate far manifold is set
aside, and density-IRLS, with a dominant-occupation support threshold, resolves
the $3<5<6$ hierarchy.  On twelve cells a single tolerance splits the three-boson
flat-band sector into six clusters, and density-IRLS returns their configuration
classes, with supports from nine sites (three disjoint CLS) down to three (a
triply occupied CLS).

The $\nu=1/3$ fractional Chern insulator shows what the objective does when a
degeneracy has no localized configurations behind it.  On the topologically
degenerate ground manifold every state has nearly the same density, so
density-IRLS returns a uniform liquid, whereas on the quasihole manifold it
localizes a single quasihole once the torus is large compared with it.  On
smaller tori the charge deficit spreads into a stripe around one cycle, the
counterpart of the unresolved interaction bands on short sawtooth rings.  The outcome of density-IRLS thus distinguishes a manifold
built from localizable objects from one whose degeneracy is topological.

Several directions follow naturally.  The density-IRLS objective is defined for
any degenerate or nearly degenerate many-body manifold and any local one-body
observable, so it applies beyond the sawtooth chain to other flat-band lattices
and to fermionic or spinful problems.  Combining the cluster-aware grouping with
symmetry-adapted seeds may resolve the richer intermediate sectors that appear at
higher filling, and a block (orthogonality-constrained) extension, in the spirit of
maximally localized Wannier functions~\cite{Marzari2012}, could target
mutually orthogonal localized many-body configurations directly.  More broadly,
the method offers a way to read physically localized structure out of the
degenerate manifolds produced by exact diagonalization without prior knowledge of
the configurations involved.

\begin{acknowledgments}
This work is supported by the National Natural Science Foundation of China (NSFC) under Grants No. 12274287 and No. 12042507 and the Innovation Program for Quantum Science and Technology No. 2021ZD0301900.
\end{acknowledgments}

\section*{Data Availability}
The data are available from the authors upon reasonable request.

\appendix

\section{Practical Numerical Details}
\label{sec:app_practical}

\subsection{Epsilon continuation}

In numerical calculations we use a geometric schedule
\begin{equation}
  \begin{aligned}
  \veps_s &= 10^{\,\eta_s}, \\
  \eta_s &=
  \log_{10}\veps_{\max}
  + \frac{s}{S-1}
  \bigl(\log_{10}\veps_{\min}-\log_{10}\veps_{\max}\bigr),
  \end{aligned}
  \label{eq:eps_schedule}
\end{equation}
for $s=0,1,\dots,S-1$.  The final iterate at one stage is used as the initial
seed for the next.  The single-particle and density-IRLS routines share this
schedule and the convergence and cleanup tolerances.

Each IRLS iteration assembles the weighted Gram matrix
$G^{(k)}=\sum_i w_i^{(k)} M_i$ and extracts its smallest eigenvector.  In the
single-particle case $M_i=Z^{\dagger}\ket{i}\!\bra{i}Z$, so a step forms
$\bm{\psi}=Z\mathbf{c}$ at $\mathcal{O}(N_{\mathrm{sites}}d)$ cost, assembles
$G=Z^{\dagger}WZ$ from a dense basis at
$\mathcal{O}(N_{\mathrm{sites}}d^2)$, and ends with a $d\times d$ Hermitian
eigensolve.  In the many-body case the density matrices $M_i$ are precomputed
once, so each iteration costs $\mathcal{O}(N_{\mathrm{sites}}d^2)$ for the
weighted sum followed by the same $d\times d$ eigensolve.  Line~3 of
Algorithm~\ref{alg:irls} clamps the density at zero because round-off can make
$\mathbf{c}^{\dagger}M_i\mathbf{c}$ slightly negative ($\sim-10^{-17}$) on empty
sites, which would exceed $\veps^2$ at late stages of the schedule.

\subsection{Post-processing and deduplication}

After each IRLS run the resulting state is normalized, gauge-fixed by making its
largest-magnitude component real and positive, thresholded at
$\tau_{\mathrm{clean}}$, and renormalized.  Two candidates are treated as
duplicates if they have the same support set
\begin{equation}
  \mathcal{S}[\psi]=\{i: |\psi_i|>\tau_{\mathrm{clean}}\}.
  \label{eq:support_set}
\end{equation}
In the many-body problem the support is defined on the one-body site density,
$\mathcal{S}[\Psi]=\{i:\rho_i>\tau_{\mathrm{supp}}\}$, with the dominant-occupation
threshold $\tau_{\mathrm{supp}}=0.1$ boson of Sec.~\ref{sec:recovery}.

\subsection{Complex Hermitian formulation}
\label{sec:app_complex}

For complex coefficient vectors, phase alignment between two consecutive iterates
is performed by
\begin{equation}
  \mathbf{c}^{(k+1)} \leftarrow
  \mathbf{c}^{(k+1)}
  e^{-i\arg\!\bigl(\braket{\mathbf{c}^{(k)}}{\mathbf{c}^{(k+1)}}\bigr)},
  \label{eq:phase_align}
\end{equation}
after which convergence is monitored through
$\|\mathbf{c}^{(k+1)}-\mathbf{c}^{(k)}\|_2$.  For real Hamiltonians this reduces
to a sign convention.

\bibliography{references}

\end{document}